\documentclass[aps,prl,reprint,superscriptaddress,longbibliography,floatfix]{revtex4-2}

\usepackage{iftex}
\ifPDFTeX
  \usepackage[utf8]{inputenc}
\fi
\usepackage[T1]{fontenc}
\usepackage{booktabs,array,mathptmx,float,tabularx,lipsum,multirow}
\usepackage{amsmath,amssymb}
\usepackage{siunitx,xcolor}
\usepackage[version=4]{mhchem}
\usepackage{graphicx,dcolumn,bm,titlesec}
\usepackage[notquote]{hanging}
\graphicspath{{figures/}{figs/}{figsgaoerb/}}

\titlespacing{\section}{0pt}{1em}{0.5em}
\titlespacing{\subsection}{0pt}{0.8em}{0.3em}

\usepackage[colorlinks,linkcolor=blue,anchorcolor=blue,citecolor=blue,urlcolor=blue]{hyperref}

\newcommand{\figref}[2][]{\hyperref[#2]{Fig.~\ref*{#2}#1}}
\newcommand{\figpairref}[3]{%
  \hyperref[#1]{Figs.~\ref*{#1}(#2) and \ref*{#1}(#3)}%
}

\begin{document}
\title{Packing-Guided Design of Hypervalent Hydrides for High-Temperature Superconductivity at Reduced Pressures}
\date{}

\author{Hao Ma}
\affiliation{State Key Laboratory of High Pressure and Superhard Materials, Key Laboratory of Material Simulation Methods \& Software of Ministry of Education, College of Physics, Jilin University, Changchun 130012, China}
\author{Tian Cui}
\email[Contact author: ]{cuitian@nbu.edu.cn}
\affiliation{State Key Laboratory of High Pressure and Superhard Materials, Key Laboratory of Material Simulation Methods \& Software of Ministry of Education, College of Physics, Jilin University, Changchun 130012, China}
\affiliation{Institute of High Pressure Physics, School of Physical Science and Technology, Ningbo University, Ningbo, 315211, China}
\author{Qiwen Jiang}
\affiliation{College of Physics and Electronic Engineering, Linyi University, Linyi 276000, China}
\author{Shumin Guo}
\affiliation{State Key Laboratory of High Pressure and Superhard Materials, Key Laboratory of Material Simulation Methods \& Software of Ministry of Education, College of Physics, Jilin University, Changchun 130012, China}
\author{Zhengtao Liu}
\affiliation{State Key Laboratory of High Pressure and Superhard Materials, Key Laboratory of Material Simulation Methods \& Software of Ministry of Education, College of Physics, Jilin University, Changchun 130012, China}
\author{Haoqi Chen}
\affiliation{State Key Laboratory of High Pressure and Superhard Materials, Key Laboratory of Material Simulation Methods \& Software of Ministry of Education, College of Physics, Jilin University, Changchun 130012, China}
\author{Zihan Zhang}
\email[Contact author: ]{zhangzh21@mails.jlu.edu.cn}
\affiliation{State Key Laboratory of High Pressure and Superhard Materials, Key Laboratory of Material Simulation Methods \& Software of Ministry of Education, College of Physics, Jilin University, Changchun 130012, China}
\author{Jing Guo}
\email[Contact author: ]{jguo@iphy.ac.cn}
\affiliation{Beijing National Laboratory for Condensed Matter Physics, Institute of Physics, Chinese Academy of Sciences, Beijing 100190, China}
\affiliation{University of Chinese Academy of Sciences, Beijing 100049, China}
\author{Defang Duan}
\email[Contact author: ]{duandf@jlu.edu.cn}
\affiliation{State Key Laboratory of High Pressure and Superhard Materials, Key Laboratory of Material Simulation Methods \& Software of Ministry of Education, College of Physics, Jilin University, Changchun 130012, China}

\begin{abstract}
Metallic hydrogen is predicted to exhibit high-temperature superconductivity, but its realization requires
extreme pressures. Chemical precompression lowers the stabilization pressure of hydrides, yet a geometric
criterion for identifying promising low-pressure superconducting motifs remains elusive. Here we establish a
packing-guided design principle that combines efficient host-lattice packing with hypervalent hydrogen-rich
building blocks. Using the atomic packing fraction as a geometric screening criterion, we identify the
CsCl-type $AX\mathrm{H}_{12}$ motif as a favorable prototype for constructing compact hydrogen-rich
frameworks. First-principles searches across ternary systems reveal a family of cubic $AX\mathrm{H}_{12}$
hydrides that become thermodynamically stable down to approximately 30~GPa. Molecular-orbital analysis of
$\mathrm{ThReH}_{12}$ demonstrates that H-derived nonbonding orbitals act as an electron reservoir for
hypervalent configurations beyond the 18-electron rule, ensuring both intraunit Re-H rigidity and H-dominant
metallicity at the Fermi level. With anharmonic effects included, $\mathrm{ThReH}_{12}$ remains dynamically
stable down to 10~GPa with a predicted $T_\mathrm{c}$ of 127--135~K and a figure of merit $S\approx3.4$, while
$\mathrm{ThWH}_{12}$ retains dynamical stability even at ambient pressure with a $T_\mathrm{c}$ of 95--102~K.
Anharmonicity also stabilizes $\mathrm{LaReH}_{12}$ at 55~GPa, yielding a $T_\mathrm{c}$ of 112--121~K. These
findings link dense packing with hypervalent bonding and provide a design strategy for low-pressure
superconducting hydrides, with potential extension from ternary to higher-order systems.
\end{abstract}

\maketitle

Metallic hydrogen has long been predicted to exhibit high-temperature superconductivity~\cite{ref01,ref02},
yet definitive experimental evidence for metallic hydrogen remains elusive even above
400~GPa~\cite{ref03,ref04,ref05}. To lower the external pressure required for hydrogen metallization, Ashcroft
proposed chemical precompression, whereby hydrogen is incorporated into a host lattice whose chemical
environment mimics the effect of external compression~\cite{ref06}. This approach can reduce the pressure
required to stabilize hydrogen-rich
superconductors~\cite{ref07,ref08,ref09,ref10,ref11,ref12,ref13,ref14,ref15,ref16,ref17,ref18,ref19,ref20,ref21,ref22,ref23,ref24,ref25}.
It has since yielded landmark examples, including $\mathrm{H}_3\mathrm{S}$ and $\mathrm{LaH}_{10}$, with
transition temperatures approaching room temperature at megabar
pressures~\cite{ref09,ref13,ref14,ref15,ref16,ref17,ref18,ref19,ref20,ref21,ref22,ref23,ref24,ref25}. Despite
these advances, a structural framework linking lattice geometry to chemical precompression is still needed to
guide the search for low-pressure hydrogen-rich phases.

Dense sphere packing provides a geometric basis for identifying candidate hydrogen-rich frameworks. Previous
studies have shown that binary and ternary dense packings can serve as structural prototypes for high-pressure
hydrides. For example, $\mathrm{LaH}_{10}$ and $\mathrm{YH}_6$ have been related to specific dense-packing
motifs~\cite{ref26,ref27,ref28}. Within a specified hard-sphere model, the atomic packing fraction (APF)
provides a quantitative basis for comparing the packing efficiencies of these frameworks. At a given pressure
and composition, a smaller volume reduces the $PV$ contribution to enthalpy, and can therefore favor compact
structure. Together, these considerations motivate the use of dense packing as geometric screening criterion
for candidate hydrogen-rich structures, although their thermodynamic stability and chemical precompression
still require further evaluation.

\begin{figure}[!t]
  \centering
  \includegraphics[width=\columnwidth]{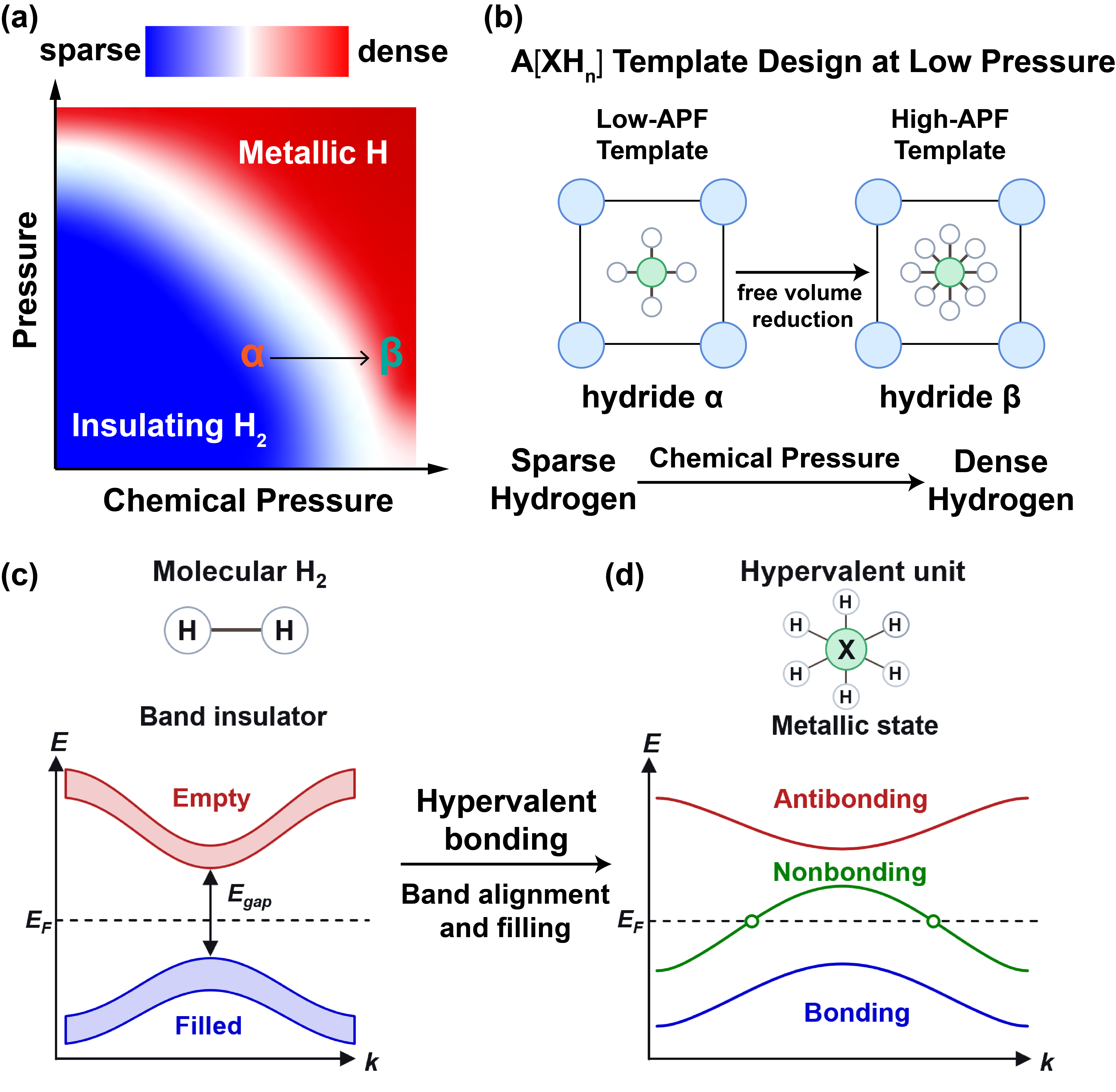}
  \caption{%
  Dense-packing model for chemical precompression in $A[X\mathrm{H}_n]$-type hydrides. (a) External and
  chemical pressure both enhance the overlap between hydrogen-derived electronic states, promoting the
  evolution of hydrogen-rich systems from a sparse molecular state toward metallicity. (b) A high-APF
  template reduces the free volume around the $X\mathrm{H}_n$ unit and imposes an effective chemical
  pressure. (c) Schematic band structure of insulating molecular hydrogen. (d) Schematic band structure of a
  metallic solid containing hydrogen-coordinated hypervalent units.
  }
  \label{fig:1}
\end{figure}

Existing ternary hydrides illustrate the complementary roles of geometric packing and chemical bonding. Many
can be described as $A[X\mathrm{H}_n]$ compounds, in which $A$ forms a precompressing host lattice around an
H-rich $X\mathrm{H}_n$ coordination unit. A class of $A[X\mathrm{H}_8]$-type hydrides was theoretically
predicted~\cite{ref29,ref30}. Among them, $\mathrm{LaBeH}_8$ was subsequently synthesized at moderate pressure
and exhibits a high $T_\mathrm{c}$~\cite{ref31}. The recent synthesis of $\mathrm{BaSiH}_8$ further
demonstrates that hydrogen-rich phases stabilized by such precompressing hosts can persist under pressure and,
through kinetic trapping upon decompression, be retained down to near-ambient pressure~\cite{ref32}. Chemical
substitution within the $A_2\mathrm{IrH}_6$ family ($A$ = Mg or Ca) also illustrates density-driven
metallization. Replacing Ca with smaller Mg atoms contracts the lattice, yielding denser
$\mathrm{Mg}_2\mathrm{IrH}_6$ with enhanced metallicity and more favorable superconducting properties than
$\mathrm{Ca}_2\mathrm{IrH}_6$~\cite{ref33,ref34,ref35}. Within Ashcroft's chemical precompression framework,
this lattice contraction enhances the overlap between hydrogen-derived orbitals, analogous to the effect of
external pressure in shortening H-H distances~\cite{ref06}. Notably, these superconducting hydrides feature
hypervalent units that transcend standard closed-shell requirements---either the octet or the 18-electron
rule---thereby helping sustain the metallic state required for superconductivity. By contrast, the
$[\mathrm{ReH}_9]^{2-}$ unit in $\mathrm{BaReH}_9$ strictly satisfies the 18-electron rule, stabilizing an
ionic insulating phase~\cite{ref36,ref37,ref38,ref39}. Together, these comparisons motivate combining a dense,
high-APF host with a hypervalent $X\mathrm{H}_n$ unit to design low-pressure hydride superconductors
(\figref{fig:1}). Geometric confinement by the host can enhance the overlap of hydrogen-derived orbitals
(\figpairref{fig:1}{a}{b}). With suitable band alignment and electron filling, a predominantly
nonbonding band can cross the Fermi level and sustain metallicity (\figpairref{fig:1}{c}{d}).

Guided by this dual design principle, we evaluate the packing efficiencies of 1:1 $A[X\mathrm{H}_n]$ host
templates by representing $A$ and [$X\mathrm{H}_n$] as effective hard spheres. Within this model, APF is
defined as the volume fraction of the unit cell occupied by these spheres. A larger APF therefore corresponds
to denser packing and a smaller interstitial void fraction. We compare NaCl- and CsCl-type templates, using
NaCl-type $\mathrm{LaBeH}_8$ as a reference structure (\figref[(c)]{fig:2}). With the effective size ratio
defined as $\eta=R_A/R_X$, the analytical APF curves exhibit a crossover in relative packing efficiency
(\figref[(a)]{fig:2}). For the candidate systems considered here ($\eta<1.7$), the CsCl-type lattice yields a
consistently higher APF than its NaCl-type counterpart (see Eqs.~S1--S29 in the Supplemental Material
(SM)~\cite{ref40} for derivations and applicable radius-ratio ranges).

\begin{figure}[!t]
  \centering
  \includegraphics[width=\columnwidth]{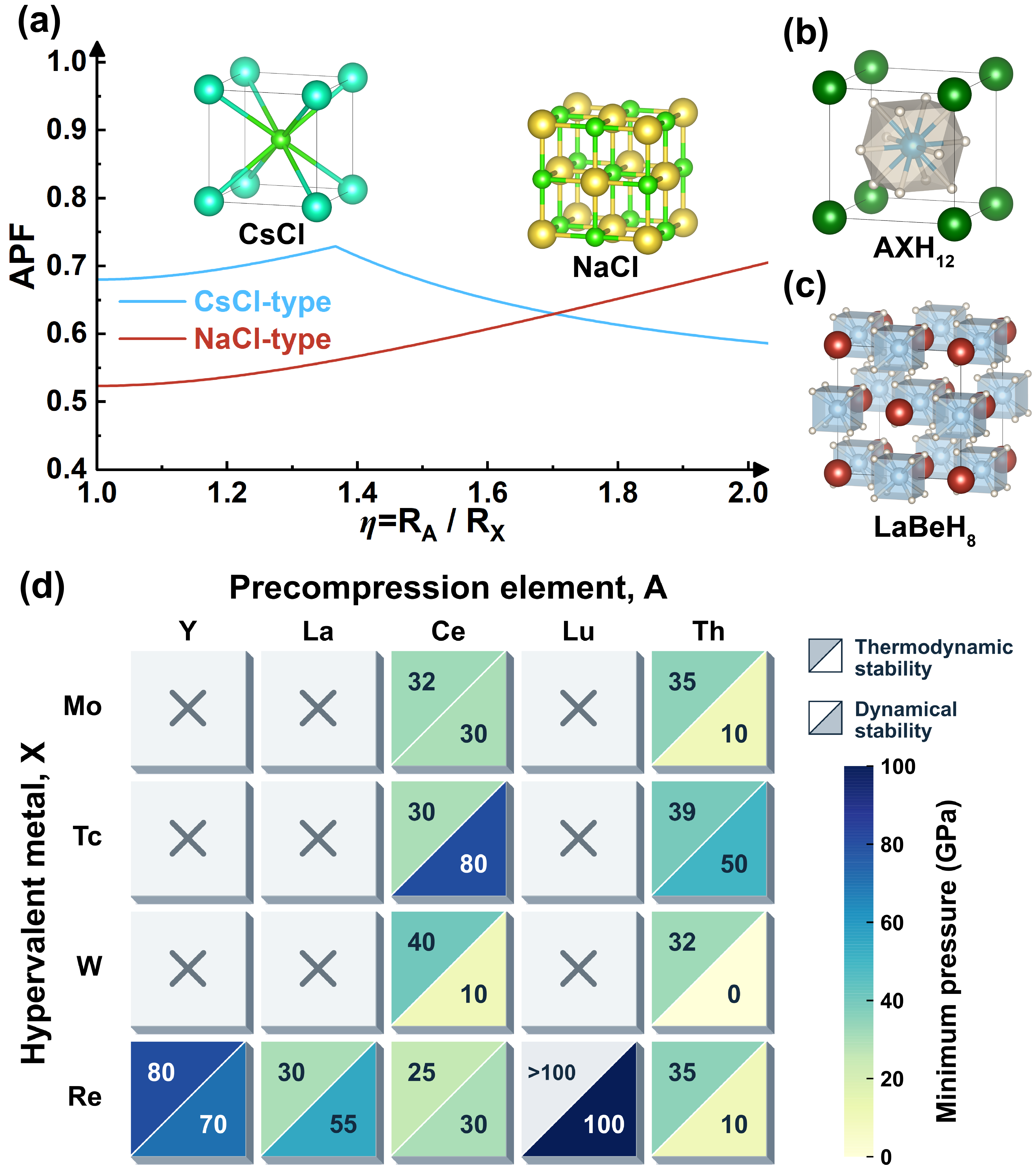}
  \caption{%
  (a) APF as a function of the radius ratio $\eta$. (b) CsCl-type $AX\mathrm{H}_{12}$ structure featuring a
  cuboctahedral $X\mathrm{H}_{12}$ unit. (c) NaCl-type $\mathrm{LaBeH}_8$ structure. (d) Minimum pressures
  required for thermodynamic and dynamical stability of the $AX\mathrm{H}_{12}$ compounds. Each cell
  represents an $A$-$X$ combination, with columns and rows identifying $A$ and $X$, respectively. The
  upper-left and lower-right triangles show the minimum pressures for thermodynamic and dynamical stability,
  respectively; both the colors and numerical labels indicate pressure. See the SM~\cite{ref40} for full
  stability data, including Figs.~S5--S36.
  }
  \label{fig:2}
\end{figure}

\begin{figure*}[!t]
  \centering
  \includegraphics[width=0.875\textwidth,height=0.72\textheight,keepaspectratio]{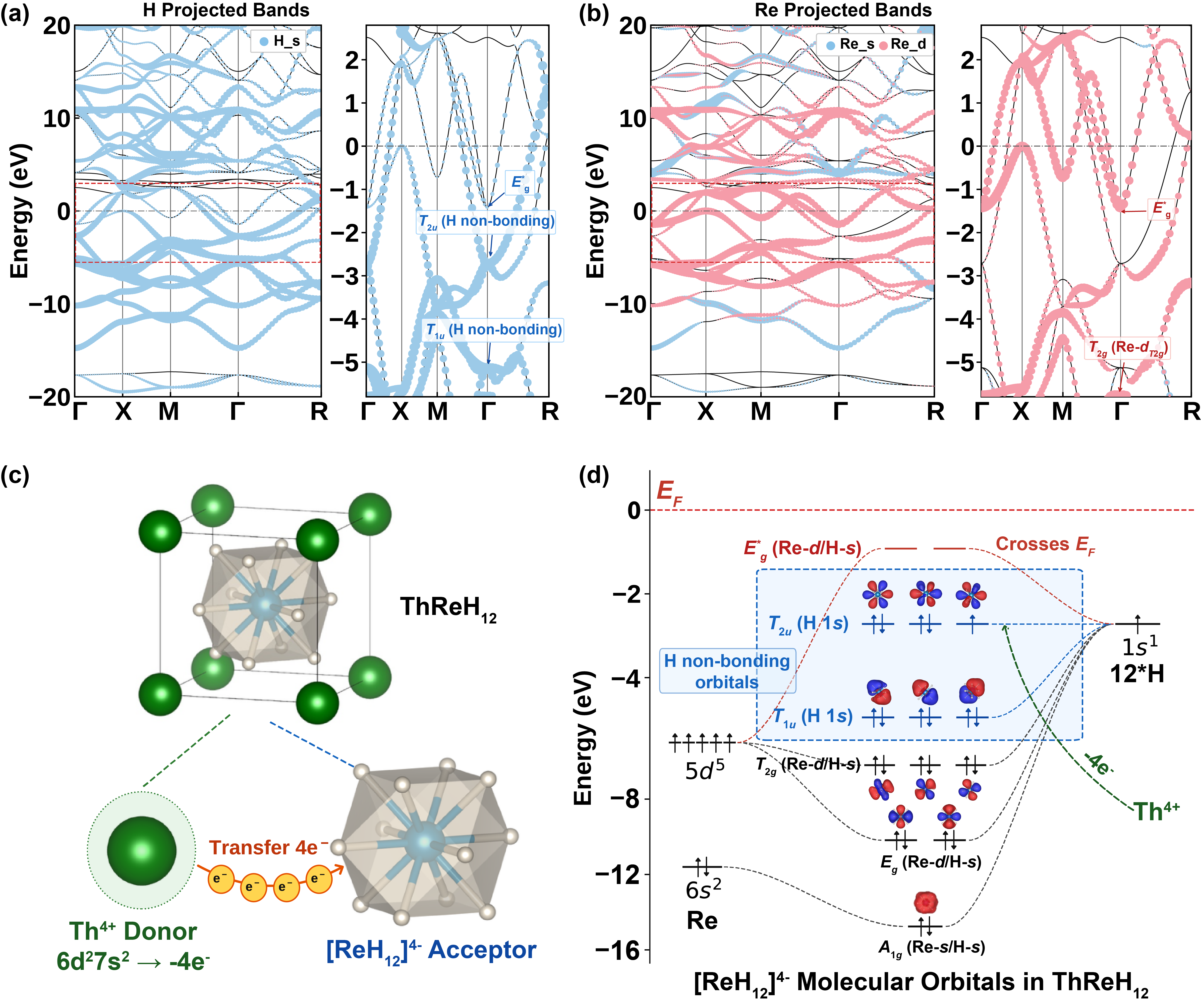}
  \caption{%
  Electronic structure and molecular-orbital picture of $\mathrm{ThReH}_{12}$ at 50~GPa. (a), (b)
  Orbital-projected band structures showing the contributions from (a) H-$s$ (light blue) and (b) Re-$s$
  (light blue) and Re-$d$ (red) orbitals. For both (a) and (b), the full energy window is shown on the left
  and an enlarged view around the Fermi level (horizontal dash-dotted line) on the right. Circle sizes are
  proportional to the corresponding orbital weights. (c) Crystal structure of $\mathrm{ThReH}_{12}$ and
  formal electron-transfer schematic illustrating the transfer of four electrons from Th to the
  $\mathrm{ReH}_{12}$ unit (see Fig.~S48 in the SM~\cite{ref40}). (d) Molecular-orbital diagram of the
  12-coordinate $[\mathrm{ReH}_{12}]^{4-}$ unit with $O_h$ symmetry at the $\Gamma$ point. The blue levels
  ($T_{1u}$ and $T_{2u}$) denote the H-derived nonbonding unit orbitals, shown in an enlarged view near
  $E_\mathrm{F}$. The green dashed arrow indicates the four-electron transfer from $\mathrm{Th}^{4+}$.
  Detailed orbital compositions and symmetry assignments are provided in Table~S2 in the SM~\cite{ref40}.
  }
  \label{fig:3}
\end{figure*}

Having selected the denser CsCl-type host template, we next consider the structural and electronic
requirements for the hydrogen-rich building block. For geometric confinement to promote a superconducting
metallic state, the precompressed unit must combine structural robustness with abundant electronic states near
the Fermi level. Hypervalent $X\mathrm{H}_{12}$ clusters can satisfy both requirements: strong intraunit $X$-H
covalent bonding stabilizes the coordination unit, while valence electrons beyond the conventional
closed-shell limit populate nonbonding or weakly antibonding states near the Fermi level to sustain
metallicity. These considerations motivate the cubic $AX\mathrm{H}_{12}$ prototype (\figref[(b)]{fig:2}), in
which a hypervalent cuboctahedral $X\mathrm{H}_{12}$ unit occupies the body center of an $A$-atom cube in a
CsCl-type arrangement. Compared with NaCl-type $\mathrm{LaBeH}_8$ (\figref[(c)]{fig:2}), this architecture
combines a more compact host template with a higher hydrogen content per formula unit, providing a structural
basis for low-pressure metallic hydrides.

To test the proposed dense-packing design principle in specific materials, we investigated the
$AX\mathrm{H}_{12}$ family ($A$ = Y, La, Ce, Lu, or Th; $X$ denotes a transition metal) using a two-stage
computational workflow. First, high-throughput phonon screening at 100~GPa identified ten dynamically stable
compounds (Fig.~S3 in the SM~\cite{ref40}). $\mathrm{CeWH}_{12}$, which is dynamically unstable at 100~GPa,
became dynamically stable at 80~GPa (Fig.~S4 in the SM~\cite{ref40}). We then tracked the phonon spectra of
all eleven compounds upon decompression to identify the lowest sampled pressure at which each remains
dynamically stable (\figref[(d)]{fig:2}). With anharmonic effects included, $\mathrm{LaReH}_{12}$ and
$\mathrm{ThReH}_{12}$ remains dynamically stable down to 55 and 10~GPa, respectively, whereas
$\mathrm{ThWH}_{12}$ retains dynamical stability even at ambient pressure. Although $\mathrm{LaReH}_{12}$
exhibits imaginary phonon frequencies at 55~GPa within the harmonic approximation, anharmonic corrections
restore its dynamical stability.

For these dynamically stable candidates, we performed variable-composition AIRSS in the corresponding
$A$-$X$-H systems, identifying the cubic $AX\mathrm{H}_{12}$ motif among the lowest-enthalpy structures.
Convex-hull constructions combined with pressure-dependent enthalpy differences show that nine of the eleven
compounds become thermodynamically stable at pressure down to approximately 30~GPa (\figref[(d)]{fig:2}).
Specifically, $\mathrm{ThReH}_{12}$, $\mathrm{ThWH}_{12}$, $\mathrm{ThTcH}_{12}$, and $\mathrm{ThMoH}_{12}$
become thermodynamically stabilized above approximately 35, 32, 39, and 35~GPa, respectively. By contrast,
trivalent $\mathrm{YReH}_{12}$ requires 80~GPa to enter the convex hull, whereas $\mathrm{LuReH}_{12}$ remains
metastable up to 100~GPa (see Fig.~S9 in the SM~\cite{ref40}).

To elucidate the microscopic origin of this low-pressure stability and its coexistence with metallicity, we
examine the electronic structure and molecular-orbital (MO) bonding of $\mathrm{ThReH}_{12}$ as a
representative example (\figref{fig:3}). Charge analysis reveals that each Th atom donates approximately
four electrons to the $\mathrm{ReH}_{12}$ unit (\figref[(c)]{fig:3}), supporting a formal
$[\mathrm{ReH}_{12}]^{4-}$ assignment with 23 valence electrons (Fig.~S48 in the SM~\cite{ref40}). In the MO
picture of the $O_h$-symmetric $[\mathrm{ReH}_{12}]^{4-}$ unit (\figref[(d)]{fig:3}), symmetry-adapted
$\mathrm{H}_{12}$ ligand-group orbitals hybridize strongly with the Re $6s$ and $5d$ orbitals to form the
fully occupied $A_{1g}$, $E_g$, and $T_{2g}$ bonding manifolds, as reflected in the projected band structures
(\figpairref{fig:3}{a}{b}). By contrast, the $T_{1u}$ and $T_{2u}$ ligand combinations lack
symmetry-matched counterparts among the Re $6s$/$5d$ valence shells and thus remain predominantly H-derived
and nonbonding with respect to Re-H interactions. Unlike the closed-shell 18-electron $[\mathrm{ReH}_9]^{2-}$
unit in $\mathrm{BaReH}_9$, the 23-electron hypervalent $[\mathrm{ReH}_{12}]^{4-}$ cluster accommodates its
extra five electrons in the $T_{2u}$ manifold rather than in strongly Re-H antibonding states. Consequently,
these $T_{2u}$-derived bands dominate the finite density of states at $E_\mathrm{F}$ (\figref[(a)]{fig:3})
while exhibiting negligible Re-H crystal orbital Hamilton population (COHP) contributions (Fig.~S49 in the
SM~\cite{ref40}). By acting as a ligand-centered electron reservoir, the $T_{2u}$ manifold stabilizes the
12-coordinate, 23-electron hypervalent $\mathrm{ReH}_{12}$ framework beyond the conventional 18-electron limit
without rendering it electronically inert. Together, these H-derived states at the Fermi level and their
strong coupling to hydrogen vibrations provide a microscopic link between hypervalent bonding, metallicity,
and superconductivity in $\mathrm{ThReH}_{12}$, while the retained intraunit bonding is consistent with its
dynamical stability at reduced pressures.

This MO analysis demonstrates how the $[\mathrm{ReH}_{12}]^{4-}$ unit accommodates electrons beyond the
conventional 18-electron count while retaining strong internal Re-H bonding. This robust intraunit bonding
justifies treating the $X\mathrm{H}_{12}$ unit as a relatively rigid structural building block within the
crystal. We therefore examine whether geometric compatibility between the $X\mathrm{H}_{12}$ unit and the $A$
sublattice can help rationalize the thermodynamic stability trends across the $AX\mathrm{H}_{12}$ family. To
this end, we adopt a local ball-and-stick hard-sphere model~\cite{ref41}, in which the $X\mathrm{H}_{12}$ unit
is embedded in the interstitial voids of the $A$ sublattice, and assess this geometric description by
comparing its analytical predictions for the lattice parameter and $X$-H distance with those obtained from
first-principles structural relaxation.

Specifically, we treat all atoms as hard spheres and each $X\mathrm{H}_{12}$ unit as a distinct building
block. Geometric contact constraints then yield analytical estimates for the lattice parameter ($L'$) and
$X$--H distance ($d_{X-\mathrm H}'$), relating the effective $X$--H distance ($d_{X-\mathrm H}''$) to the
covalent radius of $A$:

\begin{gather*}
  L' = 2 \times R_A, \\
  d_{X-\mathrm H}' = R_X + R_\mathrm H, \\
  d_{X-\mathrm H}'' = \frac{3\sqrt{2}-\sqrt{6}}{2} R_A.
\end{gather*}

Here, $R_A$, $R_X$, and $R_\mathrm{H}$ denote the covalent radii of the $A$, $X$, and H atoms, respectively,
with $R_\mathrm{H}=0.31\,\text{\AA}$~\cite{ref42} (see Eqs.~S30--S35 in the SM~\cite{ref40} for detailed
derivations).

Table~S3 in the SM~\cite{ref40} lists the DFT-relaxed lattice parameters and $X$-H distances for the eleven
$AX\mathrm{H}_{12}$ hydrides alongside the relative deviations from the hard-sphere estimates. Remarkably, for
the nine compounds that become thermodynamically stable at pressures down to approximately 30~GPa
(\figref{fig:2}), the hard-sphere model reproduces the DFT structural parameters with minimal relative
deviations. By contrast, the model estimates for $\mathrm{YReH}_{12}$ and $\mathrm{LuReH}_{12}$ deviate
markedly from the DFT results. These deviations are associated with substantially higher stabilization
pressures: 80~GPa for $\mathrm{YReH}_{12}$ and more than 100~GPa for $\mathrm{LuReH}_{12}$ (see Figs.~S9, S15,
and S25 in the SM~\cite{ref40}). Although phase stability ultimately depends on chemical bonding and competing
phases, these results demonstrate that geometric size matching serves as a reliable descriptor for the
low-pressure stability of the $AX\mathrm{H}_{12}$ family.

\begin{figure}[!t]
  \centering
  \includegraphics[width=\columnwidth]{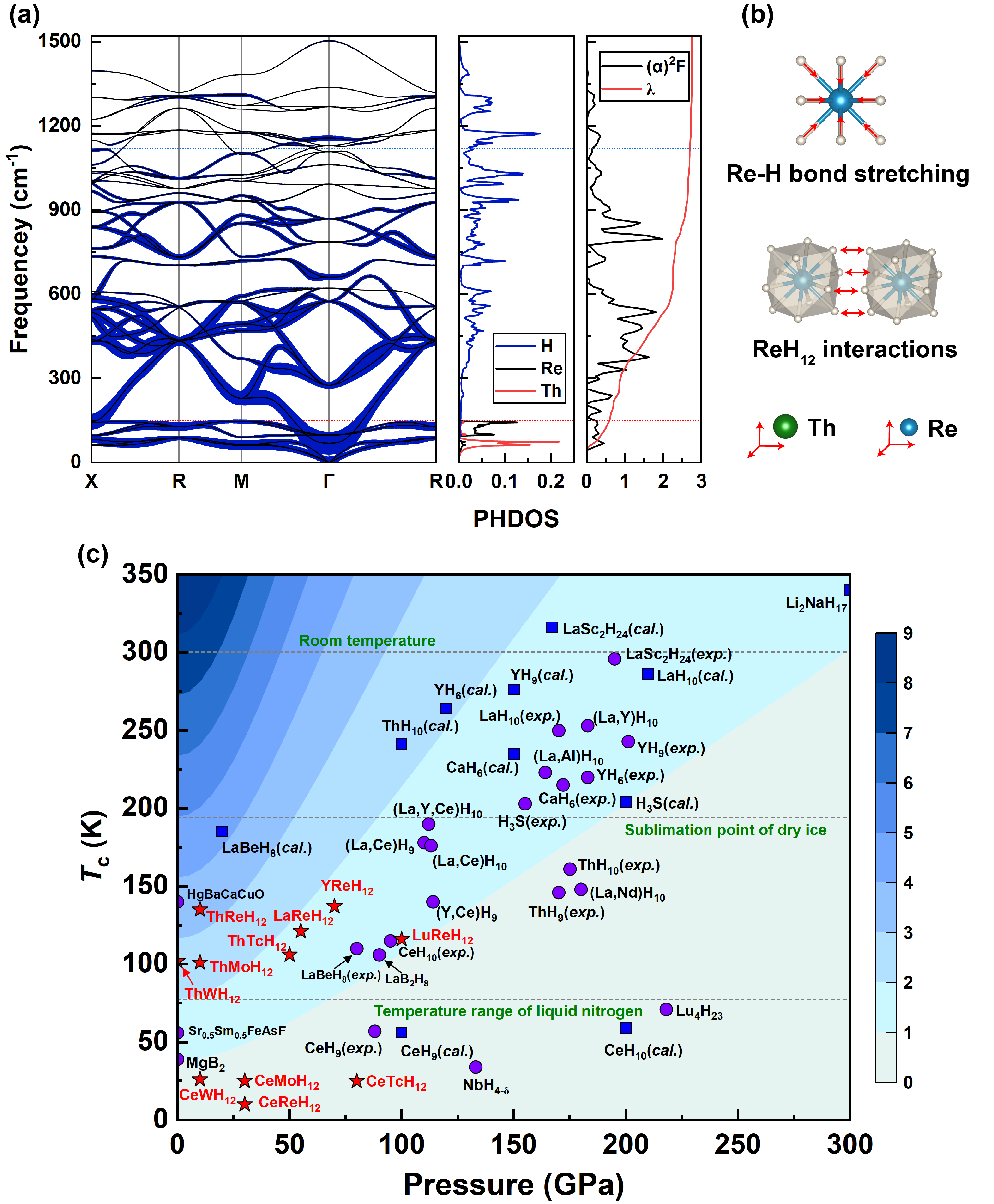}
  \caption{%
  Superconducting mechanism of $\mathrm{ThReH}_{12}$ and figure of merit across the $AX\mathrm{H}_{12}$
  family. (a) Anharmonic phonon dispersion weighted by the mode-resolved electron-phonon coupling (EPC)
  strength, projected phonon density of states, Eliashberg spectral function $\alpha^2 F(\omega)$, and
  cumulative EPC constant $\lambda$ of $\mathrm{ThReH}_{12}$ at 10~GPa. (b) Schematics of vibrational modes
  in the low-, intermediate-, and high-frequency regions. These regions are dominated by vibrations of the
  metal atoms Th and Re, interunit $\mathrm{ReH}_{12}$ vibrations, and Re-H bond stretching, respectively.
  (c) Superconducting critical temperature $T_\mathrm{c}$ versus the lowest dynamical-stability pressure.
  Red stars denote the $AX\mathrm{H}_{12}$ compounds predicted in this work (see Figs.~S72--S82 in the
  SM~\cite{ref40}). Purple circles and blue squares represent experimentally synthesized superconductors and
  previously reported theoretical predictions, respectively. The background shading represents the figure of
  merit $S=T/\sqrt{P^2+T_{\mathrm{MgB}_2}^2}$~\cite{ref29,ref43}. Reference data are taken from
  Refs.~\cite{ref08,ref09,ref10,ref11,ref13,ref14,ref15,ref21,ref22,ref23,ref24,ref25,ref29,ref31,ref44,ref45,ref46,ref47,ref48,ref49,ref50,ref51,ref52,ref53,ref54,ref55,ref56,ref57,ref58,ref59,ref60}.
  }
  \label{fig:4}
\end{figure}

Having established the electronic and geometric origins of low-pressure stability in these metallic hydrides,
we next examine the lattice dynamics and EPC of $\mathrm{ThReH}_{12}$ at 10~GPa (see \figpairref{fig:4}{a}{b} and Fig.~S60 in the SM~\cite{ref40}). Its relatively soft phonon modes lie mainly in the
intermediate-frequency regime (150--1120~cm$^{-1}$) and involve interunit H-H vibrations connecting adjacent
$\mathrm{ReH}_{12}$ units. By contrast, the high-frequency modes ($>1120$~cm$^{-1}$) are dominated by
intraunit Re-H bond stretching within the $\mathrm{ReH}_{12}$ polyhedra (\figref[(b)]{fig:4}), consistent with
strong intraunit covalent bonding. This coexistence of a locally rigid Re-H framework with relatively soft
interunit motions helps preserve structural integrity at reduced external pressures. Together with the
abundant H-derived states at $E_\mathrm{F}$, the strong EPC exemplified by these H-related vibrations
(\figref[(a)]{fig:4}) yields a high predicted $T_\mathrm{c}$ of 127--135~K for $\mathrm{ThReH}_{12}$ at 10~GPa
(Fig.~S72 in the SM~\cite{ref40}).

Extending the EPC evaluations across the $AX\mathrm{H}_{12}$ family reveals that most dynamically stable
phases maintain calculated $T_\mathrm{c}$ values above the boiling point of liquid nitrogen at comparatively
low pressures (\figref[(c)]{fig:4}). Notably, with anharmonic effects included, $\mathrm{ThWH}_{12}$ exhibits
a predicted $T_\mathrm{c}$ of 95--102~K even at ambient pressure (Fig.~S73 in the SM~\cite{ref40}), while
$\mathrm{LaReH}_{12}$ reaches 112--121~K at 55~GPa (Fig.~S81 in the SM~\cite{ref40}). High $T_\mathrm{c}$
values are likewise obtained for $\mathrm{ThTcH}_{12}$ (97--106~K at 50~GPa), $\mathrm{ThMoH}_{12}$ (94--101~K
at 10~GPa), $\mathrm{LuReH}_{12}$ (105--116~K at 100~GPa) and $\mathrm{YReH}_{12}$ (127--137~K at 70~GPa; see
Figs.~S74--S76 and S82 in the SM~\cite{ref40}). To quantify the trade-off between $T_\mathrm{c}$ and
stabilization pressure, we evaluate the superconducting figure of merit $S$ (\figref[(c)]{fig:4}). Remarkably,
when anharmonic effects are included, $\mathrm{ThReH}_{12}$ achieves $S\approx3.4$ (127--135~K at 10~GPa),
ranking second only to $\mathrm{LaBeH}_8$ among known hydrides, while its thermodynamic stabilization pressure
of approximately 35~GPa is substantially lower than the 98~GPa required for $\mathrm{LaBeH}_8$. These results
establish $\mathrm{ThReH}_{12}$ as a prime candidate for synthesis at accessible pressures and subsequent
decompression toward ambient conditions.

\textit{Conclusion.}---We have developed a geometric screening approach that connects chemical precompression with the packing
efficiency of $A[X\mathrm{H}_n]$ host templates. This approach identifies the CsCl-type arrangement as the
denser geometry than NaCl-type counterpart over the relevant radius-ratio range. Combining this template with
hypervalent $X\mathrm{H}_{12}$ units yields the cubic $AX\mathrm{H}_{12}$ family, in which nine compounds are
predicted to become thermodynamically stable down to approximately 30~GPa. Electronic-structure analysis,
exemplified by $\mathrm{ThReH}_{12}$, reveals that predominantly H-derived nonbonding states accommodate
valence electrons beyond the conventional 18-electron count, allowing rigid internal $X$-H bonding to coexist
with H-derived metallic states at the Fermi level. Agreement between hard-sphere estimates and DFT-relaxed
structures further supports geometric size matching as a useful descriptor of low-pressure stability within
this family. Notably, with anharmonic effects included, $\mathrm{ThReH}_{12}$ at 10~GPa and
$\mathrm{ThWH}_{12}$ at ambient pressure remain dynamically stable despite their thermodynamic metastability,
with predicted $T_\mathrm{c}$ values of 127--135~K and 95--102~K, respectively, while $\mathrm{LaReH}_{12}$ is
dynamically stabilized at 55~GPa with a predicted $T_\mathrm{c}$ of 112--121~K. These results establish a
design strategy that combines geometric confinement and hypervalent bonding to stabilize hydrogen-rich
metallic frameworks and promote high-temperature superconductivity at substantially reduced pressures.

\begin{acknowledgments}
This work was supported by the National Key Research and Development Program of China (Grants Nos.
2022YFA1402304, 2023YFA1406200, 2021YFA1401800 and 2025YFA1411500), National Natural Science Foundation of
China (Grants Nos. 12274169, 12474054, and No. 12122405), and Fundamental and Interdisciplinary Disciplines
Breakthrough Plan of the Ministry of Education of China (JYB2025XDXM403). Some of the calculations were
performed at the High Performance Computing Center of Jilin University and using TianHe-1($A$) at the National
Supercomputer Center in Tianjin.
\end{acknowledgments}

\makeatletter
\let\auto@bib@innerbib\@empty
\makeatother
\providecommand{\href}[2]{#2}


\begin{thebibliography}{60}

\bibitem{ref01}
E.~Wigner and H.~B.~Huntington, On the Possibility of a Metallic Modification of Hydrogen, J.~Chem. Phys. \href{https://doi.org/10.1063/1.1749590}{\textbf{3}, 764 (1935)}.

\bibitem{ref02}
N.~W.~Ashcroft, Metallic hydrogen: A high-temperature superconductor?, Phys. Rev. Lett. \href{https://doi.org/10.1103/PhysRevLett.21.1748}{\textbf{21}, 1748 (1968)}.

\bibitem{ref03}
P.~Loubeyre, F.~Occelli, and P.~Dumas, Synchrotron infrared spectroscopic evidence of the probable transition to metal hydrogen, Nature \href{https://doi.org/10.1038/s41586-019-1927-3}{\textbf{577}, 631 (2020)}.

\bibitem{ref04}
P.~Dalladay-Simpson, R.~T.~Howie, and E.~Gregoryanz, Evidence for a new phase of dense hydrogen above 325 gigapascals, Nature \href{https://doi.org/10.1038/nature16164}{\textbf{529}, 63 (2016)}.

\bibitem{ref05}
M.~I.~Eremets, A.~P.~Drozdov, P.~Kong, and H.~Wang, Semimetallic molecular hydrogen at pressure above 350~GPa, Nat. Phys. \href{https://doi.org/10.1038/s41567-019-0646-x}{\textbf{15}, 1246 (2019)}.

\bibitem{ref06}
N.~W.~Ashcroft, Hydrogen dominant metallic alloys: High temperature superconductors?, Phys. Rev. Lett. \href{https://doi.org/10.1103/PhysRevLett.92.187002}{\textbf{92}, 187002 (2004)}.

\bibitem{ref07}
H.-k. Mao, Harnessing chemical pressure, Nat. Sci. Rev. \href{https://doi.org/10.1093/nsr/nwad234}{\textbf{10}, nwad234 (2023)}.

\bibitem{ref08}
H.~Wang, J.~S.~Tse, K.~Tanaka, T.~Iitaka, and Y.~Ma, Superconductive sodalite-like clathrate calcium hydride at high pressures, Proc. Natl. Acad. Sci. U.S.A. \href{https://doi.org/10.1073/pnas.1118168109}{\textbf{109}, 6463 (2012)}.

\bibitem{ref09}
F.~Peng, Y.~Sun, C.~J.~Pickard, R.~J.~Needs, Q.~Wu, and Y.~Ma, Hydrogen Clathrate Structures in Rare Earth Hydrides at High Pressures: Possible Route to Room-Temperature Superconductivity, Phys. Rev. Lett. \href{https://doi.org/10.1103/PhysRevLett.119.107001}{\textbf{119}, 107001 (2017)}.

\bibitem{ref10}
Y.~Li, J.~Hao, H.~Liu, J.~S.~Tse, Y.~Wang, and Y.~Ma, Pressure-stabilized superconductive yttrium hydrides, Sci. Rep. \href{https://doi.org/10.1038/srep09948}{\textbf{5}, 9948 (2015)}.

\bibitem{ref11}
A.~G.~Kvashnin, D.~V.~Semenok, I.~A.~Kruglov, I.~A.~Wrona, and A.~R.~Oganov, High-Temperature Superconductivity in a Th-H System under Pressure Conditions, ACS Appl. Mater. Interfaces \href{https://doi.org/10.1021/acsami.8b17100}{\textbf{10}, 43809 (2018)}.

\bibitem{ref12}
H.~Xie, Y.~Yao, X.~Feng, D.~Duan, H.~Song, Z.~Zhang, S.~Jiang, S.~A.~T.~Redfern, V.~Z.~Kresin, C.~J.~Pickard, and T.~Cui, Hydrogen Pentagraphenelike Structure Stabilized by Hafnium: A High-Temperature Conventional Superconductor, Phys. Rev. Lett. \href{https://doi.org/10.1103/PhysRevLett.125.217001}{\textbf{125}, 217001 (2020)}.

\bibitem{ref13}
D.~Duan, Y.~Liu, F.~Tian, D.~Li, X.~Huang, Z.~Zhao, H.~Yu, B.~Liu, W.~Tian, and T.~Cui, Pressure-induced metallization of dense (H\textsubscript{2}S)\textsubscript{2}H\textsubscript{2} with high-T\textsubscript{c} superconductivity, Sci. Rep. \href{https://doi.org/10.1038/srep06968}{\textbf{4}, 6968 (2014)}.

\bibitem{ref14}
D.~F.~Duan, X.~L.~Huang, F.~B.~Tian, D.~Li, H.~Y.~Yu, Y.~X.~Liu, Y.~B.~Ma, B.~B.~Liu, and T.~Cui, Pressure-induced decomposition of solid hydrogen sulfide, Phys. Rev. B \href{https://doi.org/10.1103/PhysRevB.91.180502}{\textbf{91}, 180502 (2015)}.

\bibitem{ref15}
H.~Liu, I.~I.~Naumov, R.~Hoffmann, N.~W.~Ashcroft, and R.~J.~Hemley, Potential high-T\textsubscript{c} superconducting lanthanum and yttrium hydrides at high pressure, Proc. Natl. Acad. Sci. U.S.A. \href{https://doi.org/10.1073/pnas.1704505114}{\textbf{114}, 6990 (2017)}.

\bibitem{ref16}
W.~Sano, T.~Koretsune, T.~Tadano, R.~Akashi, and R.~Arita, Effect of Van Hove singularities on high-T\textsubscript{c} superconductivity in H\textsubscript{3}S, Phys. Rev. B \href{https://doi.org/10.1103/PhysRevB.93.094525}{\textbf{93}, 094525 (2016)}.

\bibitem{ref17}
Y.~Quan and W.~E.~Pickett, Van Hove singularities and spectral smearing in high-temperature superconducting H\textsubscript{3}S, Phys. Rev. B \href{https://doi.org/10.1103/PhysRevB.93.104526}{\textbf{93}, 104526 (2016)}.

\bibitem{ref18}
D.~A.~Papaconstantopoulos, B.~M.~Klein, M.~J.~Mehl, and W.~E.~Pickett, Cubic H\textsubscript{3}S around 200~GPa: An atomic hydrogen superconductor stabilized by sulfur, Phys. Rev. B \href{https://doi.org/10.1103/PhysRevB.91.184511}{\textbf{91}, 184511 (2015)}.

\bibitem{ref19}
R.~Akashi, Archetypical ``push the band critical point'' mechanism for peaking of the density of states in three-dimensional crystals: Theory and case study of cubic H\textsubscript{3}S, Phys. Rev. B \href{https://doi.org/10.1103/PhysRevB.101.075126}{\textbf{101}, 075126 (2020)}.

\bibitem{ref20}
N.~Bernstein, C.~S.~Hellberg, M.~D.~Johannes, I.~I.~Mazin, and M.~J.~Mehl, What superconducts in sulfur hydrides under pressure and why, Phys. Rev. B \href{https://doi.org/10.1103/PhysRevB.91.060511}{\textbf{91}, 060511 (2015)}.

\bibitem{ref21}
A.~P.~Drozdov, M.~I.~Eremets, I.~A.~Troyan, V.~Ksenofontov, and S.~I.~Shylin, Conventional superconductivity at 203 kelvin at high pressures in the sulfur hydride system, Nature \href{https://doi.org/10.1038/nature14964}{\textbf{525}, 73 (2015)}.

\bibitem{ref22}
M.~Einaga, M.~Sakata, T.~Ishikawa, K.~Shimizu, M.~I.~Eremets, A.~P.~Drozdov, I.~A.~Troyan, N.~Hirao, and Y.~Ohishi, Crystal Structure of the Superconducting Phase of Sulfur Hydride, Nat. Phys. \href{https://doi.org/10.1038/nphys3760}{\textbf{12}, 835 (2016)}.

\bibitem{ref23}
M.~Somayazulu, M.~Ahart, A.~K.~Mishra, Z.~M.~Geballe, M.~Baldini, Y.~Meng, V.~V.~Struzhkin, and R.~J.~Hemley, Evidence for Superconductivity above 260~K in Lanthanum Superhydride at Megabar Pressures, Phys. Rev. Lett. \href{https://doi.org/10.1103/PhysRevLett.122.027001}{\textbf{122}, 027001 (2019)}.

\bibitem{ref24}
I.~Errea, F.~Belli, L.~Monacelli, A.~Sanna, T.~Koretsune, T.~Tadano, R.~Bianco, M.~Calandra, R.~Arita, F.~Mauri, and J.~A.~Flores-Livas, Quantum crystal structure in the 250-kelvin superconducting lanthanum hydride, Nature \href{https://doi.org/10.1038/s41586-020-1955-z}{\textbf{578}, 66 (2020)}.

\bibitem{ref25}
A.~P.~Drozdov, P.~P.~Kong, V.~S.~Minkov, S.~P.~Besedin, M.~A.~Kuzovnikov, S.~Mozaffari, L.~Balicas, F.~F.~Balakirev, D.~E.~Graf, V.~B.~Prakapenka, E.~Greenberg, D.~A.~Knyazev, M.~Tkacz, and M.~I.~Eremets, Superconductivity at 250~K in lanthanum hydride under high pressures, Nature \href{https://doi.org/10.1038/s41586-019-1201-8}{\textbf{569}, 528 (2019)}.

\bibitem{ref26}
R.~Koshoji and T.~Ozaki, Densest ternary sphere packings, Phys. Rev. E \href{https://doi.org/10.1103/PhysRevE.104.024101}{\textbf{104}, 024101 (2021)}.

\bibitem{ref27}
R.~Koshoji, M.~Fukuda, M.~Kawamura, and T.~Ozaki, Prediction of quaternary hydrides based on densest ternary sphere packings, Phys. Rev. Mater. \href{https://doi.org/10.1103/PhysRevMaterials.6.114802}{\textbf{6}, 114802 (2022)}.

\bibitem{ref28}
S.~Torquato, Physics of sphere packings, Nat. Rev. Phys. \href{https://doi.org/10.1038/s42254-026-00925-w}{\textbf{8}, 261 (2026)}.

\bibitem{ref29}
Z.~Zhang, T.~Cui, M.~J.~Hutcheon, A.~M.~Shipley, H.~Song, M.~Du, V.~Z.~Kresin, D.~Duan, C.~J.~Pickard, and Y.~Yao, Design Principles for High-Temperature Superconductors with a Hydrogen-Based Alloy Backbone at Moderate Pressure, Phys. Rev. Lett. \href{https://doi.org/10.1103/PhysRevLett.128.047001}{\textbf{128}, 047001 (2022)}.

\bibitem{ref30}
Q.~W.~Jiang, Z.~H.~Zhang, H.~Song, Y.~B.~Ma, Y.~H.~Sun, M.~S.~Miao, T.~Cui, and D.~F.~Duan, Ternary superconducting hydrides stabilized via Th and Ce elements at mild pressures, Fundam. Res. \href{https://doi.org/10.1016/j.fmre.2022.11.010}{\textbf{4}, 550 (2024)}.

\bibitem{ref31}
Y.~Song, J.~Bi, Y.~Nakamoto, K.~Shimizu, H.~Liu, B.~Zou, G.~Liu, H.~Wang, and Y.~Ma, Stoichiometric Ternary Superhydride LaBeH\textsubscript{8} as a New Template for High-Temperature Superconductivity at 110~K under 80~GPa, Phys. Rev. Lett. \href{https://doi.org/10.1103/PhysRevLett.130.266001}{\textbf{130}, 266001 (2023)}.

\bibitem{ref32}
D.~V.~Semenok, D.~Zhou, S.~Luther, T.~Helm, H.~Kadobayashi, Y.~Nakamoto, K.~Shimizu, K.~S.~Pervakov, A.~V.~Sadakov, O.~A.~Sobolevskiy, V.~M.~Pudalov, S.~Di Cataldo, R.~Lucrezi, L.~Boeri, M.~Galasso, F.~G.~Alabarse, I.~A.~Troyan, and V.~V.~Struzhkin, Superhydrides on the way to ambient pressure: weak localization and persistent X-ray photoconductivity in BaSiH\textsubscript{8}, \href{https://arxiv.org/abs/2603.14051}{arXiv:2603.14051}.

\bibitem{ref33}
X.~Y.~Wang, W.~E.~Pickett, M.~Hutcheon, R.~P.~Prasankumar, and E.~Zurek, Why Mg\textsubscript{2}IrH\textsubscript{6} Is Predicted to Be a High-Temperature Superconductor, But Ca\textsubscript{2}IrH\textsubscript{6} Is Not, Angew. Chem. Int. Ed. \href{https://doi.org/10.1002/anie.202412687}{\textbf{63}, e202412687 (2024)}.

\bibitem{ref34}
K.~Dolui, L.~J.~Conway, C.~Heil, T.~A.~Strobel, R.~P.~Prasankumar, and C.~J.~Pickard, Feasible Route to High-Temperature Ambient-Pressure Hydride Superconductivity, Phys. Rev. Lett. \href{https://doi.org/10.1103/PhysRevLett.132.166001}{\textbf{132}, 166001 (2024)}.

\bibitem{ref35}
Z.~Zhang, D.~Duan, and T.~Cui, Metallic Hydrogen Ligand Compounds: A Potential Route to Superconducting Metallic Hydrogen at Ambient Pressure, Chin. J.~High Pressure Phys. \href{https://doi.org/10.11858/gywlxb.20251216}{\textbf{40}, 040106 (2026)}.

\bibitem{ref36}
D.~J.~Singh, M.~Gupta, and R.~Gupta, Cohesion of BaReH\textsubscript{9} and BaMnH\textsubscript{9}: Density functional calculations and prediction of (MnH\textsubscript{9})\textsuperscript{2-} salts, Phys. Rev. B \href{https://doi.org/10.1103/PhysRevB.75.035103}{\textbf{75}, 035103 (2007)}.

\bibitem{ref37}
T.~Muramatsu, W.~K.~Wanene, M.~Somayazulu, E.~Vinitsky, D.~Chandra, T.~A.~Strobel, V.~V.~Struzhkin, and R.~J.~Hemley, Metallization and superconductivity in the hydrogen-rich ionic salt BaReH\textsubscript{9}, J.~Phys. Chem. C \href{https://doi.org/10.1021/acs.jpcc.5b03709}{\textbf{119}, 18007 (2015)}.

\bibitem{ref38}
G.~Markopoulos, P.~Kroll, and R.~Hoffmann, Compressing the most hydrogen-rich inorganic ion, J.~Am. Chem. Soc. \href{https://doi.org/10.1021/ja908345e}{\textbf{132}, 748 (2010)}.

\bibitem{ref39}
E.~Orgaz and M.~Gupta, Electronic structure of BaReH\textsubscript{9}, J.~Alloys Compd. \href{https://doi.org/10.1016/S0925-8388(99)00422-3}{\textbf{293--295}, 217 (1999)}.

\bibitem{ref40}
See Supplemental Material at [URL will be inserted by publisher] for detailed information on thermodynamic stability, phonon dispersion, molecular dynamics, crystal band structure, electronic density of states, and crystal structural information.

\bibitem{ref41}
A.~Smirnov, S.~Ponomarev, V.~Tarasovskii, V.~Rybal'chenko, A.~Vasin, and V.~Belov, Hard-sphere close-packing models: possible applications for developing promising ceramic and refractory materials, Glass Ceram. \href{https://doi.org/10.1007/s10717-019-00083-9}{\textbf{75}, 345 (2019)}.

\bibitem{ref42}
B.~Cordero, V.~Gómez, A.~E.~Platero-Prats, M.~Revés, J.~Echeverría, E.~Cremades, F.~Barragán, and S.~Alvarez, Covalent radii revisited, Dalton Trans., \href{https://doi.org/10.1039/B801115J}{2832 (2008)}.

\bibitem{ref43}
C.~J.~Pickard, I.~Errea, and M.~I.~Eremets, Superconducting hydrides under pressure, Annu. Rev. Condens. Matter Phys. \href{https://doi.org/10.1146/annurev-conmatphys-031218-013413}{\textbf{11}, 57 (2020)}.

\bibitem{ref44}
W.~Chen, D.~V.~Semenok, X.~Huang, H.~Shu, X.~Li, D.~Duan, T.~Cui, and A.~R.~Oganov, High-Temperature Superconducting Phases in Cerium Superhydride with a T\textsubscript{c} up to 115~K below a Pressure of 1 Megabar, Phys. Rev. Lett. \href{https://doi.org/10.1103/PhysRevLett.127.117001}{\textbf{127}, 117001 (2021)}.

\bibitem{ref45}
L.~Ma, K.~Wang, Y.~Xie, X.~Yang, Y.~Y.~Wang, M.~Zhou, H.~Y.~Liu, X.~H.~Yu, Y.~S.~Zhao, H.~B.~Wang, G.~T.~Liu, and Y.~M.~Ma, High-Temperature Superconducting Phase in Clathrate Calcium Hydride CaH\textsubscript{6} up to 215~K at a Pressure of 172~GPa, Phys. Rev. Lett. \href{https://doi.org/10.1103/PhysRevLett.128.167001}{\textbf{128}, 167001 (2022)}.

\bibitem{ref46}
P.~Kong, V.~S.~Minkov, M.~A.~Kuzovnikov, A.~P.~Drozdov, S.~P.~Besedin, S.~Mozaffari, L.~Balicas, F.~F.~Balakirev, V.~B.~Prakapenka, S.~Chariton, D.~A.~Knyazev, E.~Greenberg, and M.~I.~Eremets, Superconductivity up to 243~K in the yttrium-hydrogen system under high pressure, Nat. Commun. \href{https://doi.org/10.1038/s41467-021-25372-2}{\textbf{12}, 5075 (2021)}.

\bibitem{ref47}
X.-L.~He, W.~Zhao, Y.~Xie, A.~Hermann, R.~J.~Hemley, H.~Liu, and Y.~Ma, Predicted hot superconductivity in LaSc\textsubscript{2}H\textsubscript{24} under pressure, Proc. Natl. Acad. Sci. U.S.A. \href{https://doi.org/10.1073/pnas.2401840121}{\textbf{121}, e2401840121 (2024)}.

\bibitem{ref48}
Y.~Song, C.~Ma, H.~Wang, M.~Zhou, Y.~Qi, W.~Cao, S.~Li, H.~Liu, G.~Liu, and Y.~Ma, Room-Temperature Superconductivity at 298~K in Ternary La-Sc-H System at High-pressure Conditions, \href{https://arxiv.org/abs/2510.01273}{arXiv:2510.01273}.

\bibitem{ref49}
Z.~Li, X.~He, C.~Zhang, K.~Lu, B.~Min, J.~Zhang, S.~Zhang, J.~Zhao, L.~Shi, Y.~Peng, S.~Feng, Z.~Deng, J.~Song, Q.~Liu, X.~Wang, R.~Yu, L.~Wang, Y.~Li, J.~D.~Bass, V.~Prakapenka, S.~Chariton, H.~Liu, and C.~Jin, Superconductivity above 70~K observed in lutetium polyhydrides, Sci. China Phys. Mech. Astron. \href{https://doi.org/10.1007/s11433-023-2101-9}{\textbf{66}, 267411 (2023)}.

\bibitem{ref50}
J.~Bi, Y.~Nakamoto, P.~Zhang, K.~Shimizu, B.~Zou, H.~Liu, M.~Zhou, G.~Liu, H.~Wang, and Y.~Ma, Giant enhancement of superconducting critical temperature in substitutional alloy (La,Ce)H\textsubscript{9}, Nat. Commun. \href{https://doi.org/10.1038/s41467-022-33743-6}{\textbf{13}, 5952 (2022)}.

\bibitem{ref51}
W.~Chen, X.~Huang, D.~V.~Semenok, S.~Chen, D.~Zhou, K.~Zhang, A.~R.~Oganov, and T.~Cui, Enhancement of superconducting properties in the La-Ce-H system at moderate pressures, Nat. Commun. \href{https://doi.org/10.1038/s41467-023-38254-6}{\textbf{14}, 2660 (2023)}.

\bibitem{ref52}
D.~V.~Semenok, I.~A.~Troyan, A.~G.~Ivanova, A.~G.~Kvashnin, I.~A.~Kruglov, M.~Hanfland, A.~V.~Sadakov, O.~A.~Sobolevskiy, K.~S.~Pervakov, I.~S.~Lyubutin, K.~V.~Glazyrin, N.~Giordano, D.~N.~Karimov, A.~L.~Vasiliev, R.~Akashi, V.~M.~Pudalov, and A.~R.~Oganov, Superconductivity at 253~K in lanthanum-yttrium ternary hydrides, Mater. Today \href{https://doi.org/10.1016/j.mattod.2021.03.025}{\textbf{48}, 18 (2021)}.

\bibitem{ref53}
L.-C.~Chen, T.~Luo, Z.-Y.~Cao, P.~Dalladay-Simpson, G.~Huang, D.~Peng, L.-L.~Zhang, F.~A.~Gorelli, G.-H.~Zhong, H.-Q.~Lin, and X.-J.~Chen, Synthesis and superconductivity in yttrium-cerium hydrides at high pressures, Nat. Commun. \href{https://doi.org/10.1038/s41467-024-46133-x}{\textbf{15}, 1809 (2024)}.

\bibitem{ref54}
S.~Chen, Y.~Qian, X.~Huang, W.~Chen, J.~Guo, K.~Zhang, J.~Zhang, H.~Yuan, and T.~Cui, High-temperature superconductivity up to 223~K in the Al stabilized metastable hexagonal lanthanum superhydride, Nat. Sci. Rev. \href{https://doi.org/10.1093/nsr/nwad107}{\textbf{11}, nwad107 (2024)}.

\bibitem{ref55}
S.~Chen, Y.~Wang, F.~Bai, X.~Wu, X.~Wu, A.~Pakhomova, J.~Guo, X.~Huang, and T.~Cui, Superior superconducting properties realized in quaternary La-Y-Ce hydrides at moderate pressures, J.~Am. Chem. Soc. \href{https://doi.org/10.1021/jacs.4c02586}{\textbf{146}, 14105 (2024)}.

\bibitem{ref56}
D.~V.~Semenok, A.~G.~Kvashnin, A.~G.~Ivanova, V.~Svitlyk, V.~Y.~Fominski, A.~V.~Sadakov, O.~A.~Sobolevskiy, V.~M.~Pudalov, I.~A.~Troyan, and A.~R.~Oganov, Superconductivity at 161~K in thorium hydride ThH\textsubscript{10}: Synthesis and properties, Mater. Today \href{https://doi.org/10.1016/j.mattod.2019.10.005}{\textbf{33}, 36 (2020)}.

\bibitem{ref57}
D.~An, L.~J.~Conway, D.~Duan, Z.~Zhang, Q.~Jiang, H.~Song, Z.~Huo, C.~J.~Pickard, and T.~Cui, Prediction of Thermodynamically Stable Room-Temperature Superconductors in Li-Na Hydrides Under High Pressure, Adv. Funct. Mater. \href{https://doi.org/10.1002/adfm.202418692}{\textbf{35}, 2418692 (2025)}.

\bibitem{ref58}
X.~Song, X.~Hao, X.~Wei, X.-L.~He, H.~Liu, L.~Ma, G.~Liu, H.~Wang, J.~Niu, and S.~Wang, Superconductivity above 105~K in nonclathrate ternary lanthanum borohydride below megabar pressure, J.~Am. Chem. Soc. \href{https://doi.org/10.1021/jacs.3c14205}{\textbf{146}, 13797 (2024)}.

\bibitem{ref59}
C.~Ma, Y.~Ma, H.~Wang, H.~Wang, M.~Zhou, G.~Liu, H.~Liu, and Y.~Ma, Hydrogen-Vacancy-Induced Stable Superconducting Niobium Hydride at High Pressure, J.~Am. Chem. Soc. \href{https://doi.org/10.1021/jacs.4c15868}{\textbf{147}, 11028 (2025)}.

\bibitem{ref60}
H.~J.~Choi, D.~Roundy, H.~Sun, M.~L.~Cohen, and S.~G.~Louie, The origin of the anomalous superconducting properties of MgB\textsubscript{2}, Nature \href{https://doi.org/10.1038/nature00898}{\textbf{418}, 758 (2002)}.

\end{thebibliography}
\end{document}